\documentclass[12pt,a4paper]{article}
\usepackage{natbib}
\usepackage{graphicx} %
\graphicspath{{figures/}}
\usepackage{xcolor}
\usepackage{booktabs} 
\usepackage{amssymb}
\usepackage[ruled,vlined]{algorithm2e}
\usepackage{caption}
\usepackage{subcaption}
\usepackage[percent]{overpic}
\usepackage{amsthm}
\usepackage{amsmath}
\usepackage{placeins}
\usepackage{tikz}
\usetikzlibrary{arrows.meta, positioning}
\usepackage{setspace}
\def\bse{\begin{eqnarray*}}
\def\ese{\end{eqnarray*}}
\def\be{\begin{eqnarray}}
\def\ee{\end{eqnarray}}

\def\bbeta{\boldsymbol{\beta}}
\usepackage{bm}
\newtheorem{assumption}{ Assumption}
\newtheorem{Th}{Theorem}

\newtheorem{Def}{Definition}

\newtheorem{proposition}{Proposition}

\newtheorem{Cor}{Corollary}
\usepackage{amsmath} 
\usepackage[normalem]{ulem}
\usepackage{xcolor}

\usepackage{graphicx}
\usepackage{hyperref}
\hypersetup{hidelinks}
\definecolor{maroon(html/css)}{rgb}{0.5, 0.0, 0.0}
\usepackage{algorithmic}
\setcitestyle{authoryear,round}
\makeatletter
\renewcommand{\algocf@captiontext}[2]{#1\algocf@typo. \AlCapFnt{}#2}

\def\@algocf@capt@plain{top}
\renewcommand{\algocf@makecaption}[2]{%
  \addtolength{\hsize}{\algomargin}%
  \sbox\@tempboxa{\algocf@captiontext{#1}{#2}}%
  \ifdim\wd\@tempboxa >\hsize%
    \hskip .5\algomargin%
    \parbox[t]{\hsize}{\algocf@captiontext{#1}{#2}}%
  \else%
    \global\@minipagefalse%
    \hbox to\hsize{\box\@tempboxa}%
  \fi%
  \addtolength{\hsize}{-\algomargin}%
}
\makeatother

\def\bbeta{\boldsymbol{\beta}}

\def\E{\mathbb{E}}

\def\bse{\begin{eqnarray*}}
\def\ese{\end{eqnarray*}}
\title{Multi-Source Domain Adaptation via Alignment-Guided Distributionally Robust Learning}

\begin{document}
\author{
Zirui Wang\textsuperscript{1}, 
Zijian Guo\textsuperscript{2}, Tianying Wang\textsuperscript{3}\thanks{Tianying.Wang@colostate.edu} and Molei Liu\textsuperscript{4}\thanks{moleiliu@bjmu.edu.cn}\\[0.5em]
\textsuperscript{1}Department of Statistics and Data Science, Tsinghua University\\
\textsuperscript{2}Center for Data Science, Zhejiang University\\
\textsuperscript{3}Department of Statistics, Colorado State University\\
\textsuperscript{4}Center for Data Science, Peking University
}

\date{}

\maketitle
\thispagestyle{empty}
\baselineskip=20pt

\begin{abstract}
We study multi-source unsupervised domain adaptation with labelled
source and unlabelled target data. Standard approaches rely on
transferability of the conditional outcome distribution given
observed covariates. This assumption may fail when unmeasured
outcome-relevant covariates induce latent shifts between source and
target populations. We formulate this uncertainty through
source-specific ambiguity sets with divergence budgets.
{To combine complementary restrictions across sources, we propose alignment-guided distributionally robust learning. The method maps each ambiguity set to a set of plausible target predictive moments. It then selects the predictor that maximises the worst-case
reward over the intersection of these sets.}
Under joint compatibility, {this intersection} contains the true target
moment and yields a robust lower bound no smaller than any
single-source bound. Our estimators adopt orthogonal correction and
cross-fitting, with extensions to continuously indexed sources and
kernel ridge regression. We establish risk convergence for the
constrained estimators and, under additional profile regularity
conditions, a fast coefficient convergence rate for finite-source
linear prediction.
Simulations demonstrate reduced moment uncertainty and improved
predictive performance under admissible latent shifts.
{Among five kernel ridge regression methods evaluated on} National Health and Nutrition Examination Survey data, {our method} achieves the highest mean $R^2$ for all 14 outcomes.
\end{abstract}
{%
\noindent\textbf{Keywords:} Alignment; Distributionally robust optimization; Domain adaptation; Multi-source data; Partial identification.
\par}
\begingroup
\setstretch{1.6}
\selectfont
\section{Introduction}\label{sec:intro}

Prediction models are often trained in labelled source populations
and deployed in a target population with unobserved outcomes.
A standard assumption is conditional transferability, where the conditional
distribution of the outcome \(Y\) given observed covariates \(X\)
is the same across populations. This allows the source outcome model
to be combined with the target covariate distribution, for example
by reweighting source observations to adjust for covariate shift
\citep{gretton2009covariate}.

{Conditional transferability can be difficult to justify in observational biomedical and socioeconomic studies. Clinical characteristics, socioeconomic conditions, and behaviours
that are unmeasured or recorded only coarsely may affect the outcome
\citep{sturmer2005adjusting,do2008link}. Let \(U\) collect such variables. The conditional distribution \(Y\mid X,U\) may be stable across populations even when the observed-covariate distribution \(Y\mid X\) is not. Because neither \(U\) nor target outcomes are observed, transferability given \((X,U)\) generally leaves the
target outcome distribution only partially identified
\citep{manski2003partial,tamer2010partial,molinari2020microeconometrics}.}

We characterise this uncertainty through source-specific divergence
budgets on shifts in the conditional distribution of \(U\mid X\).
This restriction yields a set of candidate target distributions
consistent with the labelled source data and the observed target
covariate distribution, and hence a set of plausible target predictive
moments. Distributionally robust optimization (DRO) selects
a predictor that maximizes the worst-case reward over compatible
target distributions. With multiple sources, these moment restrictions
can provide complementary information about the same target quantity.

\subsection{Related work}

{Our work relates to statistical transfer learning, transportability,
and unsupervised domain adaptation (UDA)
\citep{li2022transfer,degtiar2023review}.
UDA methods typically express source--target differences through observed covariates or learned representations \citep{shimodaira2000improving,ganin2016domain,long2018transferable,ren2020generalized}, while multi-source extensions combine heterogeneous sources through weighting, matching, adversarial fitting, or aggregation \citep{Mansour2008domain,zhao2018adversial,peng2019moment,wen2020domain}. These approaches generally rely on transferability conditions
stated in terms of observed data. In our setting, the covariates needed for transferability may be unobserved, so a transferable observed structure may not exist. Recent work partially identifies latent content representations under structural generative assumptions for multi-source UDA \citep{liu2025latent}. By contrast, latent covariates define a source-specific ambiguity set
for the target outcome distribution.}

A second related literature addresses unmeasured variables through proxy
measurements or sensitivity analysis for partial identification. Proxy
and proximal methods rely on auxiliary measurements to identify causal
effects \citep{miao2018identifying,cui2024semiparametric} or target
predictors under latent shift \citep{tsai2024proxy}. Recent
multi-domain work further shows that imperfect proxies can
still point-identify the target regression function \citep{rahiminasab2026point}.
Their result requires a solvable proxy bridge and a
full-column-rank matrix of source-specific mixing weights
over the latent classes defined by the proxy. 
Other methods exploit high-dimensional perturbations or linear structural
causal models to handle hidden confounding and concept shift
\citep{cevid2020spectral,guo2022doubly,sun2024decorrelating,dharmakeerthi2026learning}.
Rather than imposing completeness, rank, or parametric structural
conditions for point identification, we formulate latent shifts within a
partial-identification framework. Specifically, we adapt $f$-sensitivity
ambiguity sets \citep{jin2025sensitivity} to construct source-specific
moment bounds for target prediction, connecting our approach to
sensitivity analysis \citep{tan2006distributional} and partial
identification \citep{yadlowsky2022bounds}.

Our method builds on DRO under distributional shifts
\citep{duchi2021learning,sinha2017certifying,wang2025representation}.
In the single-source setting, robust policy learning under
conditional distribution shifts has been studied under
pointwise Kullback--Leibler (KL) constraints \citep{wang2024distributionally}.
Doubly anchored DRO incorporates unlabelled target information
through divergence constraints around the source distribution
and a target reference distribution \citep{kepplinger2026doubly}. With multiple sources, Group DRO \citep{sagawa2019distributionally}
and maximin effects \citep{meinshausen2015maximin} optimize
worst-case performance across individual source domains.
DRoL \citep{wang2025distributionally}, GART \citep{xiong2026gart},
and GUARD \citep{xiong2026guard} consider mixtures of source
distributions, with the latter two incorporating labelled target data. Related DRO formulations intersect distributional or moment
neighbourhoods to combine information from heterogeneous data
\citep{rychener2026wasserstein,li2026harnessing,taskesen2021sequential}.
Our distinction lies in how the source-specific restrictions
are constructed. We derive observable restrictions on the
target predictive moment from conditional latent-shift
budgets and the observed target covariate distribution.
Alignment then combines these restrictions without requiring
target outcomes or identification of latent covariates.

{Finally, the incorporation of heterogeneous sources connects our method
to anchor regression and causal invariance learning. Anchor regression constructs predictors that are stable under perturbations
generated by observed anchor variables
\citep{rothenhausler2021anchor,kook2022distributional,shi2023learning},
while causal invariance methods exploit source heterogeneity to identify
stable variables, mechanisms, or representations
\citep{peters2016causal,rojas2018invariant,arjovsky2019invariant,shen2025causality}. Our method instead exploits heterogeneous sources to sharpen restrictions on a common, partially identified target moment.}

\subsection{Contributions}
Our contributions are threefold. First, we develop alignment-guided distributionally robust learning (AG-DRoL)
for multi-source unsupervised domain adaptation under latent
covariate shifts. We derive an observable characterization of 
target predictive moments compatible with source data under conditional divergence budgets.
This requires neither latent covariate identification nor
labelled target data.
Intersecting these moment sets combines complementary source
restrictions while preserving a valid lower bound on the
target prediction reward. We characterise exactly when
alignment strictly improves the optimized single-source
bound. The framework covers linear prediction with finitely many sources and further extends to continuously
indexed sources and kernel ridge regression (KRR).

Second, we develop orthogonal alignment and balancing
constraints to mitigate the first-order bias from
density ratio estimation.
The resulting estimators are constructed via cross-fitting. We establish worst-case risk
convergence and square-root parameter rates for the constrained
estimators across all settings. For finite-source linear prediction, additional local
regularity of the divergence profiles yields a sharper
coefficient convergence rate matching the combined
approximation and estimation errors.
The proof relies on a local Karush--Kuhn--Tucker (KKT) error bound and allows
linearly dependent active constraint gradients and zero
multipliers on binding constraints.

Third, we evaluate AG-DRoL in simulations and an application to the
National Health and Nutrition Examination Survey (NHANES)
\citep{nhanes}. {In the finite-source linear setting, alignment substantially reduces the width of the predictive moment set along the signal direction. Across the three simulation settings, AG-DRoL generally reduces upper-tail prediction errors while keeping average accuracy competitive.} Across five unlabelled NHANES target cycles, {AG-DRoL ranks first among the five KRR methods in mean $R^2$ for all 14 outcomes and in worst-cycle $R^2$ for 12 of the 14.}

The remainder of the paper is organized as follows. Section~\ref{sec:pop}
introduces the source-specific ambiguity sets for latent covariate shifts, derives their observed  moment representations, and defines the aligned robust criterion.
Section~\ref{sec:debias} develops the estimation procedure based on orthogonal constraints and cross-fitting. Section~\ref{sec:thm} presents the theoretical results for the
finite-source estimator and the continuously indexed and kernel-prediction
extensions. Sections~\ref{sec:sim} and~\ref{sec:real} present the simulation
studies and NHANES analysis, respectively. Section~\ref{sec:dis} concludes with a discussion of the scope,
limitations, and possible extensions of the framework.

\section{Population formulation}\label{sec:pop}

{We consider multi-source unsupervised domain adaptation with sources indexed by \(z\in\mathcal Z\). The source index may take
finitely many values, with \(\mathcal Z=\{1,\ldots,K\}\), or vary
continuously over \(\mathcal Z\subseteq\mathbb R\). In the source samples, we observe labelled data \((X,Y)\), where \(X\in\mathcal X\subset\mathbb R^p\) is the observed covariate vector and \(Y\) is the outcome. For each source indexed by \(z\in\mathcal Z\), let \(P^z_{X,Y}=P_X^zP^z_{Y\mid X}\) denote its distribution. For the target distribution \(Q_0\), we observe only
unlabelled samples from its covariate marginal \(Q_X\). We aim to construct a predictor of \(Y\) based on \(X\) for this target population.}

A natural approach is to transfer the predictive model learned from
the sources to the target population. However, the conditional distribution
of \(Y\mid X\) may differ,
potentially reflecting differences in unobserved covariates relevant to the
outcome. For each source \(z\), let \(U_z\) denote such covariates. We assume that the conditional distribution
of \(Y\mid X,U_z\) is transferable between source \(z\) and the target
population, while allowing both the marginal distribution of \(X\) and the
conditional distribution of \(U_z\mid X\) to differ. Because neither \(U_z\) nor target outcomes are observed, the target conditional distribution \(Q_{0,Y\mid X}\) is generally not identifiable. We therefore evaluate predictors over a class of candidate target
distributions \(P\) satisfying \(P_X=Q_X\). For a predictor \(m\), define its prediction reward on the candidate target \(P\) as
\[
R(m;P)
:=\frac{1}{2}\E_P\left\{Y^2-[Y-m(X)]^2\right\}=
\E_P\left\{Ym(X)-\frac12m(X)^2\right\}.
\]
This reward equals one half of the improvement in squared prediction
loss relative to the zero predictor.

\subsection{Distributionally robust domain adaptation}
\label{sec:single}
We first consider a single source \(z\).  We characterise the observed covariate shift by the density ratio
$r_z(x)=\mathrm dQ_X(x)/\mathrm dP_X^z(x)$, under \(Q_X\ll P_X^z\). {Here, for two distributions \(M\) and \(N\),
\(M\ll N\) means that \(M\) is absolutely continuous with respect to \(N\)}.
We now formalize the set of candidate target distributions that are ``compatible'' with the source \(z\).

\begin{Def}
\label{def:source_target_compatibility}
Fix \(z\in\mathcal Z\) and \(\Gamma\in[0,\infty)\). Consider a candidate target distribution \(P\) with covariate marginal \(P_X=Q_X\). Consider extensions of \(P^z_{X,Y}\) and \(P_{X,Y}\) to a common
augmented space with auxiliary covariates \(U_z\).
We say that \(P\) is compatible with source \(z\) at budget \(\Gamma\)
if such extensions exist and satisfy
\[
P^z_{Y\mid X,U_z}=P_{Y\mid X,U_z},\qquad
\E_{P_X^z}
D_f\left(P_{U_z\mid X}\mathrel{\|}P^z_{U_z\mid X}\right)
\leq \Gamma.
\]
Here \(f:\mathbb R_+\to\mathbb R\) is a convex function satisfying \(f(1)=0\). We define that
\(D_f(M\|N):=\int f(dM/dN){dN}\) if \(M\ll N\), and \(D_f(M\|N):=+\infty\) otherwise.
\end{Def}
We assume that {\em the true target distribution \(Q_0\) is compatible with source \(z\) at budget \(\Gamma\)}. Definition~\ref{def:source_target_compatibility} allows transferability from
source \(z\) to the target conditional on \((X,U_z)\). It therefore relaxes the standard transferability assumption imposed on
\(Y\mid X\). {The second condition limits the shift in \(U_z\mid X\). It requires the
conditional \(f\)-divergence
\(D_f(P_{U_z\mid X}\|P^z_{U_z\mid X})\), averaged over the source
covariate distribution \(P_X^z\), to be no larger than \(\Gamma\).
Similar \(f\)-divergence ambiguity sets are defined by
\citet{jin2025sensitivity} for sensitivity
analysis on the average treatment effect under unmeasured confounding.} Here, we view \(U_z\) as auxiliary covariates and do not require it to have a causal interpretation.

Compatibility with source \(z\) generally restricts the possible
target distributions without identifying a unique one. We therefore define the
 ambiguity set induced by source $z$
\[
\mathcal C_z(\Gamma)
:=
\left\{
P:
P_X=Q_X,\ 
P\text{ is compatible with source }z\text{ at budget }\Gamma
\right\}.
\]
If \(Q_0\) is compatible with source \(z\) at budget \(\Gamma\), then
\(Q_0\in\mathcal C_z(\Gamma)\). The single-source robust decision rule maximizes the worst-case
reward over this ambiguity set:
\be\label{eq:single_source_dro_distributional}
m_z
\in
\arg\max_{m}
\inf_{P\in\mathcal C_z(\Gamma)}
R(m;P).
\ee
The rule in \eqref{eq:single_source_dro_distributional}
optimizes prediction reward against the most adverse latent shifts
allowed by source-specific compatibility at budget \(\Gamma\).
For every predictor \(m\), compatibility of the true target
distribution ensures that
$R(m;Q_0)\geq
\inf_{P\in\mathcal C_z(\Gamma)}R(m;P).$
Thus, \(m_z\) maximizes a reward guarantee that holds across all
target distributions in \(\mathcal C_z(\Gamma)\), providing
robustness to uncertainty in the latent shift.

The preceding distributional formulation applies to general predictor
classes. We now specialize to linear predictors
\(m_{\bbeta}(x)=x^\top\bbeta\) and later extend the analysis to nonparametric
prediction. For \(P\in\mathcal C_z(\Gamma)\), define
\(\mu(P):=\E_P(XY)\) and
\(\Sigma_Q:=\E_{Q_X}(XX^\top)\). The reward in \eqref{eq:single_source_dro_distributional} can then be written as
\be\label{eq:reward}
R(\bbeta;P)
=
R(\bbeta;\mu(P)),
\quad\mbox{where}\quad
R(\bbeta;\mu)
:=
\mu^\top\bbeta
-
\frac12\bbeta^\top\Sigma_Q\bbeta.
\ee
Thus, for linear predictors, \(P\) affects the reward only through the
predictive moment \(\mu(P)\). The next proposition gives an observable
characterization of all such moments.
\begin{proposition}
\label{prop:latent_observed_equivalence}
Fix \(z\in\mathcal Z\) and \(\Gamma\in[0,\infty)\). Define the source-specific moment set
\[
\mathcal M_z(\Gamma)
:=
\left\{
\E_{P^z}\{r_z(X)h(X,Y)XY\}:~
\begin{aligned}
&h\geq 0,\quad \E_{P^z}\{h(X,Y)\mid X\}=1,\\
&\E_{P^z}\{f(h(X,Y))\}\leq\Gamma
\end{aligned}
\right\},
\]
where \(h\) ranges over measurable functions of \((X,Y)\). We have
\[
\left\{\mu(P):P\in\mathcal C_z(\Gamma)\right\}
=
\mathcal M_z(\Gamma).
\]
If \(Q_0\) is compatible with source \(z\) at budget \(\Gamma\), then \(\mu_0:=\E_{Q_0}(XY)\in\mathcal M_z(\Gamma)\).
\end{proposition}
Proposition~\ref{prop:latent_observed_equivalence} represents
the feasible predictive moments through observable weights \(h(X,Y)\).
Every compatible augmentation induces a feasible weight, and
conversely, every feasible weight defines a target distribution
that admits a compatible augmentation.
Together with \eqref{eq:reward}, this equivalence transforms
the single-source distributional problem
\eqref{eq:single_source_dro_distributional} into an optimization
over \(\mathcal M_z(\Gamma)\), requiring neither identification
nor estimation of \(U_z\):
\be\label{eq:beta_z_def}
\bbeta_z^*
\in
\arg\max_{\bbeta\in\mathbb R^p}
\inf_{\mu\in\mathcal M_z(\Gamma)}
R(\bbeta;\mu).
\ee
The proof of Proposition~\ref{prop:latent_observed_equivalence}
is provided in Supplementary Section~S.1.1.

\subsection{Multi-source alignment}
\label{sec:multi_source_alignment}
Suppose that the true target distribution \(Q_0\) is compatible
with every source \(z\in\mathcal Z\) at a common divergence
budget \(\Gamma\).
By Proposition~\ref{prop:latent_observed_equivalence}, the true
target moment \(\mu_0=\E_{Q_0}(XY)\) belongs to every
\(\mathcal M_z(\Gamma)\).
We combine the source-specific restrictions by intersecting
these moment sets:
\[
\mathcal M_{\mathrm{AG}}(\Gamma)
:=
\bigcap_{z\in\mathcal Z}
\mathcal M_z(\Gamma).
\]
Equivalently, \(\mu\in\mathcal M_{\mathrm{AG}}(\Gamma)\) if, for every
source \(z\in\mathcal Z\), there exists a nonnegative reweighting
function \(h_z(X,Y)\) such that
\be\label{eq:constraints}
\mu=
\E_{P^z}\{r_z(X)h_z(X,Y)XY\},
\qquad
\E_{P^z}(h_z\mid X)=1,
\qquad
\E_{P^z}\{f(h_z)\}\le\Gamma .
\ee
Each source may admit a different candidate distribution, reweighting
function \(h_z\), and auxiliary covariates \(U_z\). Alignment requires
only that the source-specific restrictions support the same predictive
moment \(\mu\). Hence, \(\mathcal M_{\mathrm{AG}}(\Gamma)\) aligns the
source restrictions in the moment space relevant to linear prediction.

Given the aligned moment set, we define the aligned population target by
\be\label{eq:beta_AG}
\bbeta_{\mathrm{AG}}^*\in
\arg\max_{\bbeta\in\mathbb R^p}
\inf_{\mu\in\mathcal M_{\mathrm{AG}}(\Gamma)}
R(\bbeta;\mu).
\ee
When \(Q_0\) is compatible with every source,
\(\mu_0\in\mathcal M_{\mathrm{AG}}(\Gamma)\), and hence, for every
\(\bbeta\in\mathbb R^p\),
$\inf_{\mu\in\mathcal M_{\mathrm{AG}}(\Gamma)}
R(\bbeta;\mu)
\leq R(\bbeta;\mu_0)
=R(\bbeta;Q_0)$.
The worst-case reward in \eqref{eq:beta_AG} therefore gives a valid
lower bound on the reward under the true target distribution.
We next characterise when combining source restrictions improves
this optimized lower bound.

\begin{proposition}
\label{prop:alignment_gain}
Fix a divergence budget \(\Gamma\). Suppose that \(\Sigma_Q\)
is positive definite and that the aligned and source-specific
moment sets are nonempty, convex, and compact.
For \(\mathcal S=\mathcal M_{\mathrm{AG}}(\Gamma)\) or
\(\mathcal S=\mathcal M_z(\Gamma)\), \(z\in\mathcal Z\), we have
$\max_{\bbeta\in\mathbb R^p}
\inf_{\mu\in\mathcal S}R(\bbeta;\mu)
=
\min_{\mu\in\mathcal S}
\frac12\mu^\top\Sigma_Q^{-1}\mu$.
The quadratic objective has a unique minimizer over each set.
The robust predictors are also unique and satisfy
\[
\bbeta_{\mathrm{AG}}^*
=
\Sigma_Q^{-1}
\arg\min_{\mu\in\mathcal M_{\mathrm{AG}}(\Gamma)}
\frac12\mu^\top\Sigma_Q^{-1}\mu,
\qquad
\bbeta_z^*
=
\Sigma_Q^{-1}
\arg\min_{\mu\in\mathcal M_z(\Gamma)}
\frac12\mu^\top\Sigma_Q^{-1}\mu.
\]
Moreover, for every \(z\in\mathcal Z\),
\[
\begin{aligned}
&\inf_{\mu\in\mathcal M_{\mathrm{AG}}(\Gamma)}
R(\bbeta_{\mathrm{AG}}^*;\mu)
-
\inf_{\mu\in\mathcal M_z(\Gamma)}
R(\bbeta_z^*;\mu)\geq
\frac12
(\bbeta_{\mathrm{AG}}^*-\bbeta_z^*)^\top
\Sigma_Q
(\bbeta_{\mathrm{AG}}^*-\bbeta_z^*)
\geq 0.
\end{aligned}
\]
The gain over source \(z\) is strictly positive if and only if
\(\Sigma_Q\bbeta_z^*\notin\mathcal M_{\mathrm{AG}}(\Gamma)\).
\end{proposition}
Proposition~\ref{prop:alignment_gain} identifies the robust
predictor through the feasible moment closest to the origin
in the \(\Sigma_Q^{-1}\) geometry.
Alignment improves the optimized worst-case reward over source \(z\)
if and only if the intersection excludes its minimizing moment.
The quadratic lower bound quantifies this gain through the
change in prediction coefficients.
To improve upon the best single-source bound, alignment must
exclude the minimizing moment of every source achieving that bound.
Supplementary Section~S.1.2 gives a concrete example
of strict improvement.

{The preceding result concerns worst-case performance. We next examine the average performance of the aligned solution across
new populations. For illustration, we consider a latent-variable hyperpopulation model with
population-specific random coefficients. For each source \(z\in\mathcal Z\), let \(P_z\) be generated by
\[
X\sim N(0,I_p),\qquad
U\mid X\sim N(\gamma_z^\top X,1),\qquad
Y=X^\top\bbeta_0+\alpha U,
\]
where \(\bbeta_0\neq0\), \(\alpha\neq0\). The coefficient vectors
\(\{\gamma_z:z\in\mathcal Z\}\) are drawn independently from a distribution
\(H\) on \(\mathbb R^p\) with mean zero.
We aim to predict \(Y\) by the observed covariates \(X\) in a new
target population \(P_0\). The target population
\(P_0\) follows the same model with an independent draw \(\gamma_0\sim H\). Although the model for \(Y\mid X,U\) is shared across populations,
the population-specific dependence of \(U\) on \(X\) induces $
\E_z(Y\mid X)=X^\top(\bbeta_0+\alpha\gamma_z).$ This resembles a random-effects model in meta-analysis
\citep{higgins2009re,jackson2011multivariate}, with the coefficient
deviation \(\alpha\gamma_z\) arising from the latent covariate \(U\).

We control the allowed
shift in the conditional distribution of \(U\mid X\) across populations with an \(f\)-divergence budget
\(\Gamma\). Here we specialize to conditional KL divergence by taking
\(f(t)=t\log t-t+1\).
Fix \(\Gamma\) large enough that \(P_0\) is compatible with every source
\(P_z\). Under this specification, source \(z\) induces the moment set
\[
\mathcal M_z(\Gamma)
=
\left\{
\mu\in\mathbb R^p:
\|\mu-(\bbeta_0+\alpha\gamma_z)\|^2
\leq 2\alpha^2\Gamma
\right\}.
\]
By compatibility, the target coefficient
\(\bbeta_0+\alpha\gamma_0\) belongs to
\(\mathcal M_{\mathrm{AG}}(\Gamma)
=\bigcap_{z\in\mathcal Z}\mathcal M_z(\Gamma)\).
Let \(\bbeta_{\mathrm{AG}}^*\) and \(\bbeta_z^*\) denote the aligned and single-source prediction coefficients.

We evaluate average prediction error in a new population with
an independent coefficient draw \(\gamma\sim H\).
Assuming \(\E_{\gamma\sim H}\|\gamma\|_2^2<\infty\), the
\(L_2\) error for predicting its conditional mean satisfies
$\E_{\gamma\sim H}\!\left[
\|\bbeta-(\bbeta_0+\alpha\gamma)\|_2^2
\right]
=
\|\bbeta-\bbeta_0\|_2^2
+
\alpha^2\E_{\gamma\sim H}\!\left[\|\gamma\|_2^2\right]$.
Thus, a predictor closer to \(\bbeta_0\) has smaller average
prediction error across new populations.
For geometric illustration, the following proposition compares
the single-source and aligned multi-source solutions
in a two-dimensional setting.
We consider source shifts of both signs and bound their magnitudes
so that \(\bbeta_0\) lies in every moment set.
\begin{proposition}
\label{prop:collinear_multisource_projection}
Suppose \(p=2\), \(\bbeta_0=(0,b)^\top\) with \(b>0\), and
\(\gamma_z=(s_z,0)^\top\) for each \(z\in\mathcal Z\). Assume that
$\min_{z\in\mathcal Z}s_z<0<\max_{z\in\mathcal Z}s_z,
$ $
\max_{z\in\mathcal Z}|s_z|\leq\sqrt{2\Gamma}$,
and
$b\geq 2|\alpha|\sqrt{2\Gamma}$.
Let \(\bbeta_{\mathrm{AG}}^*\) be the aligned multi-source solution associated
with \(\mathcal M_{\mathrm{AG}}(\Gamma)\), and let
\(\bbeta_z^*\) be the single-source solution associated with
\(\mathcal M_z(\Gamma)\). Then
\[
\|\bbeta_{\mathrm{AG}}^*-\bbeta_0\|_2
\leq
\|\bbeta_z^*-\bbeta_0\|_2,
\qquad z\in\mathcal Z.
\]
\end{proposition}
Figure~\ref{fig:moment_align} illustrates how alignment
moves the robust solution farther from the origin.
Under the conditions of
Proposition~\ref{prop:collinear_multisource_projection},
the aligned solution is no farther from \(\bbeta_0\) than
any single-source solution and therefore achieves at least
as high an average prediction reward across new populations.
\begin{figure}[!ht]
\centering
\includegraphics[width=0.6\linewidth]
{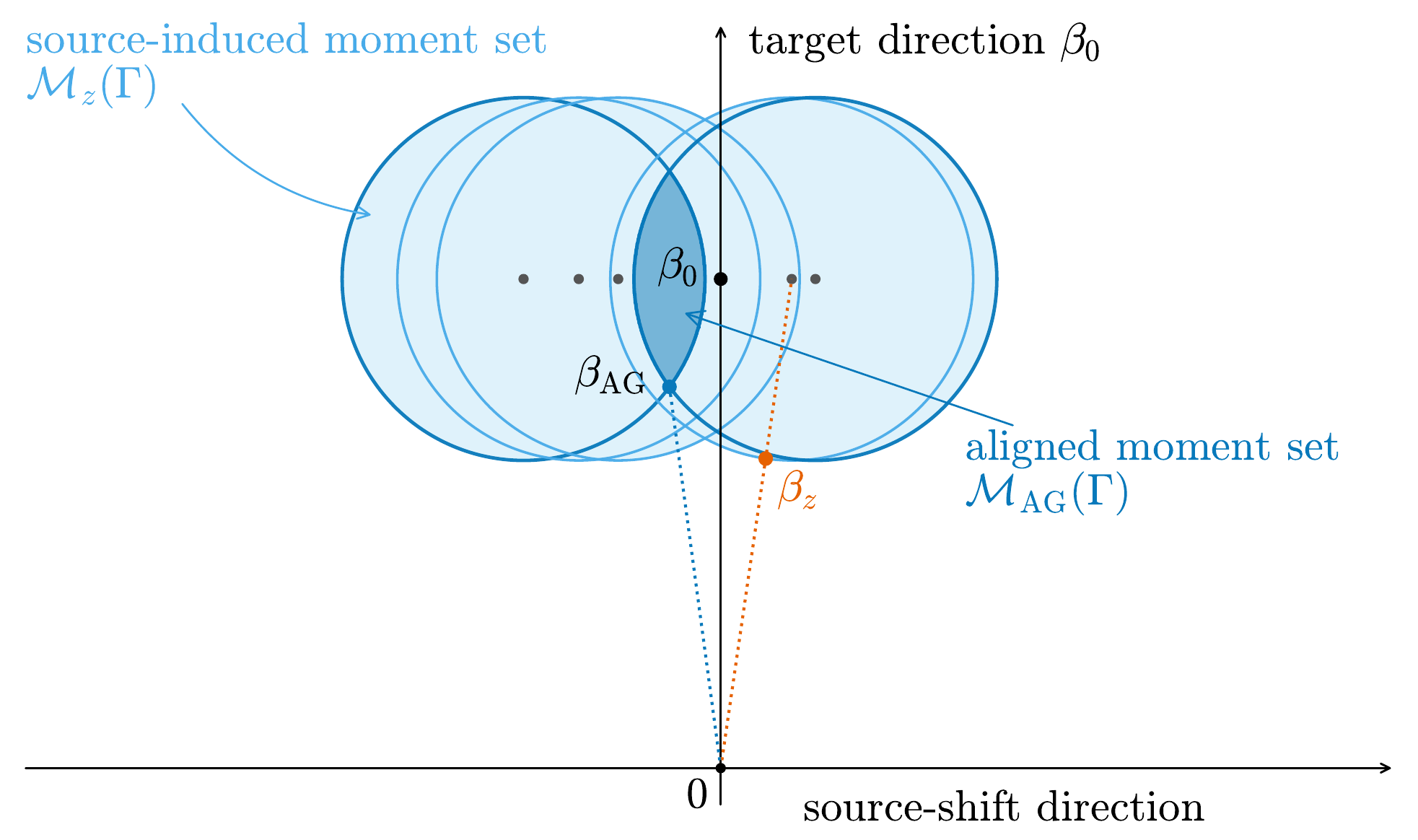}
\captionsetup{font=footnotesize}
\caption{Geometry of moment-set alignment in
Proposition~\ref{prop:collinear_multisource_projection}.
The circles represent source-specific moment sets,
and the shaded region represents their intersection.
Source shifts are orthogonal to \(\bbeta_0\).}
\label{fig:moment_align}
\end{figure}}

\paragraph{Extension to kernel methods.}
The same alignment idea naturally extends to prediction in a
reproducing kernel Hilbert space (RKHS).
Let \((\mathcal R,\langle\cdot,\cdot\rangle_{\mathcal R})\)
be an RKHS with bounded kernel \(k\), and consider predictors
\(m_w(x)=\langle w,k(x,\cdot)\rangle_{\mathcal R}\),
where \(w\in\mathcal R\).
Define the RKHS-valued predictive moment and target
covariance operator by
$\mu_{\mathcal R}(P)
=
\E_P\{Yk(X,\cdot)\},
$ and $
\mathcal T_Q
=
\E_{Q_X}\{k(X,\cdot)\otimes k(X,\cdot)\}$.
For RKHS prediction, we regularize the reward with a ridge
penalty of strength \(\lambda>0\).
Since \(P_X=Q_X\), the regularized reward can be written as
\[
R_\lambda(w;P)
=
R_\lambda\bigl(w;\mu_{\mathcal R}(P)\bigr),
\qquad
R_\lambda(w;\mu)
=
\langle w,\mu\rangle_{\mathcal R}
-
\frac12\langle w,(\mathcal T_Q+\lambda I)w\rangle_{\mathcal R},
\qquad \mu\in\mathcal R.
\]
As in the linear case, a candidate target distribution
affects the reward only through its predictive moment.

For each source \(z\), we define
\(\mathcal M_{z,\mathcal R}(\Gamma)\) by replacing \(XY\) in
Proposition~\ref{prop:latent_observed_equivalence} with
\(Yk(X,\cdot)\).
The conditional normalisation and divergence restrictions
on the observable weights are unchanged.
The aligned RKHS moment set is
$\mathcal M_{\mathrm{AG},\mathcal R}(\Gamma)
=
\bigcap_{z\in\mathcal Z}
\mathcal M_{z,\mathcal R}(\Gamma)$.
The aligned population target is defined by
\[
w_{\mathrm{AG},\lambda}^*
\in
\arg\max_{w\in\mathcal R}
\inf_{\mu\in\mathcal M_{\mathrm{AG},\mathcal R}(\Gamma)}
R_\lambda(w;\mu).
\]
Its finite-balancing counterpart \(w_\lambda^*\) is defined
in Supplementary Section~S.2.4.
\section{Estimation and implementation}\label{sec:debias}

We now develop estimators of the population targets.
We first define a relaxed population moment set through
finite-dimensional covariate balancing. We then construct
debiased estimators and describe their numerical implementation,
including calibration of the divergence budget.
\subsection{Finite-dimensional balancing}

The conditional normalisation
\(\E_{P^z}\{h_z(X,Y)\mid X\}=1\) ensures that reweighting by
\(r_z(X)h_z(X,Y)\) preserves the target covariate marginal \(Q_X\).
For estimation, we replace this conditional restriction with
a finite collection of covariate balancing conditions.
Let \(\varphi:\mathcal X\to\mathbb R^{d_\varphi}\) be a feature map
with constant first component, \(\varphi_1(x)\equiv1\).
We define the relaxed population moment set as
\begin{equation}
\label{eq:pop_M}
\mathcal M(\Gamma)
:=
\left\{
\mu\in\mathbb R^p:
\begin{array}{l}
\text{for every }z\in\mathcal Z,\text{ there exists a}\\
\text{nonnegative measurable }h_z\text{ such that}\\
A_z(\mu,h_z)=0,\quad
B_z(h_z)=0,\quad
D_z(h_z)\leq\Gamma
\end{array}
\right\},
\end{equation}
where the alignment, balancing, and divergence maps are constructed
by
\begin{align}
A_z(\mu,h_z)
&:=
\E_{P^z}\{r_z(X)h_z(X,Y)XY\}-\mu,
\label{eq:align_map}\\
B_z(h_z)
&:=
\E_{P^z}\{r_z(X)h_z(X,Y)\varphi(X)\}
-\E_{Q_X}\{\varphi(X)\},
\label{eq:balance}\\
D_z(h_z)
&:=
\E_{P^z}\{f(h_z(X,Y))\}.
\label{eq:divergence_map}
\end{align}
The constraints \(A_z(\mu,h_z)=0\) and \(D_z(h_z)\leq\Gamma\)
encode the alignment and divergence restrictions derived in
Proposition~\ref{prop:latent_observed_equivalence}. The constraint \(B_z(h_z)=0\) replaces
\(\E_{P^z}\{h_z(X,Y)\mid X\}=1\) with balancing conditions
on the finite-dimensional map \(\varphi(X)\).
The constant component \(\varphi_1\equiv1\) ensures
\(\E_{P^z}\{r_z(X)h_z(X,Y)\}=1\).
The remaining components match selected covariate moments
between the reweighted source distribution and \(Q_X\). This is a finite-dimensional form
of covariate moment matching \citep{gretton2012kernel}.

Exact conditional normalisation implies these balancing conditions,
so \(\mathcal M_{\mathrm{AG}}(\Gamma)\subseteq\mathcal M(\Gamma)\).
Applying the projection argument of
Proposition~\ref{prop:alignment_gain} to \(\mathcal M(\Gamma)\), we
define the population target under finite balancing as
\be\label{eq:beta_pop}
\mu^*
=
\arg\min_{\mu\in\mathcal M(\Gamma)}
\frac12\mu^\top\Sigma_Q^{-1}\mu,
\qquad
\bbeta^*=\Sigma_Q^{-1}\mu^*.
\ee
The larger moment set can yield a more conservative optimized
robust reward than the exact aligned set. For nested feature maps,
enriching \(\varphi\) adds balancing conditions and can tighten
this population relaxation.

\subsection{Empirical implementation}

We now construct an empirical analogue of the population problem
in Equation~\eqref{eq:beta_pop}. Suppose that we observe unlabelled target covariates
$\{X_i^{(Q)}\}_{i=1}^N
\overset{\mathrm{i.i.d.}}{\sim} Q_X$
and labelled source observations
$\{(X_j,Y_j,Z_j):j\in\mathcal I_n\}
$, $
(X_j,Y_j)\mid Z_j=z\sim P^z_{X,Y}$,
where \(Z_j\in\mathcal Z\) indexes the source. Define the target
empirical expectation as
$\widehat{\E}_Q[\phi]
:=
{N}^{-1}\sum_{i=1}^N\phi(X_i^{(Q)})$.
Let
$\widehat{\mathcal Z}_n
:=
\{Z_j:j\in\mathcal I_n\}
\subseteq\mathcal Z$
be the set of observed source indices. For
each \(z\in\widehat{\mathcal Z}_n\), define its empirical mean operator
\begin{equation}
\label{eq:source_emp_operator}
\widehat{\E}_z[\psi]
:=
\sum_{j\in\mathcal I_n}\omega_z(j)\psi(X_j,Y_j),
\end{equation}
where \(\omega_z(j)\geq0\) and
\(\sum_{j\in\mathcal I_n}\omega_z(j)=1\). This operator represents within-source averages in the finite-source
setting and localized averages in the continuous-index setting.
When \(\mathcal Z=\{1,\ldots,K\}\) for some fixed $K$, we assume that every source is represented,
so that \(\widehat{\mathcal Z}_n=\mathcal Z\). The empirical mean within source \(z\) is obtained by setting
$\omega_z(j)
=
{n_z}^{-1}{\mathbf 1\{Z_j=z\}}
$, where
$
n_z
=
\sum_{j\in\mathcal I_n}\mathbf 1\{Z_j=z\}$.
For finitely many sources, let \(n=\min_z n_z\).
For continuously indexed sources, let \(n=|\mathcal I_n|\) denote the total source sample size.
{In the continuously indexed setting, consider a nonnegative
kernel \(\mathcal K\) satisfying
\(\int_{\mathbb R}\mathcal K(u)\,du=1\), with localisation
bandwidth \(b_n>0\).
For \(z\in\widehat{\mathcal Z}_n\), define
\be\label{eq:cts_weight}
\omega_z(j)
=
\frac{\mathcal K_{b_n}(Z_j-z)}
{\sum_{\ell\in\mathcal I_n}\mathcal K_{b_n}(Z_\ell-z)},
\qquad
\mathcal K_{b_n}(u)
=
b_n^{-1}\mathcal K(u/b_n),
\ee
whenever the denominator is positive.
We adopt the Gaussian kernel in the numerical implementation.}

We approximate the reweighting functions \(h_z\) within finite-dimensional
sieve classes \(\mathcal H_n(z)\). Let
\(\bm b_n(x,y)=\{b_1(x,y),\ldots,b_{q_n}(x,y)\}^{\top}\)
be a prespecified vector of basis functions of the observed
covariates \(X\) and outcome \(Y\), and let
\(0<a<1<b<\infty\) be fixed bounds on the candidate weights.
For each finite source \(z\), let
\(\mathcal S_n(z)=\operatorname{span}\{b_1,\ldots,b_{q_n}\}\)
denote the unrestricted linear sieve space. Define
$\mathcal H_n(z)
:=
\left\{
h_z:
h_z(x,y)=\bm b_n(x,y)^\top\theta_z,\quad
a\leq h_z(x,y)\leq b
\right\}$,
with a separate coefficient vector \(\theta_z\) for each source.
In the continuous-index setting, define
$\mathcal H_n(z)
:=
\left\{
h_z:
h_z(x,y)=\bm b_n(x,y)^\top\Theta\bm s_n(z),\quad
a\le h_z(x,y)\le b
\right\}$,
where $\bm s_n(z)$ is a $J_n$-dimensional B-spline basis.
All sections share a common coefficient matrix $\Theta$,
optimized jointly.
{The theoretical continuous-source estimator imposes the uniform
H\"older bound in Assumption~S.6(2) in both the preliminary
and final optimizations.}

A direct plug-in construction replaces population expectations
with empirical averages and \(r_z\) with an estimator \(\widehat r_z\) in \eqref{eq:align_map}--\eqref{eq:divergence_map}. The density ratio \(r_z\) is an unknown nuisance function, which is typically
estimated by nonparametric or flexible machine-learning methods. Its
estimation error enters alignment and balancing maps at first order, potentially introducing plug-in bias. We propose a double machine learning method to remove the first-order impact of
nuisance estimation on \eqref{eq:align_map} and \eqref{eq:balance}. Specifically, we introduce the nuisance regression functions for augmentation:
\[
m_{z,h}(x)
:=
\E_{P^z}\{Yh(X,Y)\mid X=x\},
\qquad
\ell_{z,h}(x)
:=
\E_{P^z}\{h(X,Y)\mid X=x\}.
\]
We estimate
\(m_{z,h}\) and \(\ell_{z,h}\) by flexible machine-learning or nonparametric
methods, and denote the resulting estimators by \(\widehat m_{z,h}\) and
\(\widehat\ell_{z,h}\), respectively.

With these nuisance estimators, we define the debiased empirical constraints
as
\begin{align}
\widehat A_z(\mu,h_z)
&:=
\widehat{\E}_{z}\!\Big[
\widehat r_z(X)\,X
\{Yh_z(X,Y)-\widehat m_{z,h_z}(X)\}
\Big]
+\widehat{\E}_{Q}\!\big[X\,\widehat m_{z,h_z}(X)\big]
-\mu,
\label{eq:aug_mu}\\
\widehat B_z(h_z)
&:=
\widehat{\E}_{z}\!\Big[
\widehat r_z(X)\,\varphi(X)
\{h_z(X,Y)-\widehat\ell_{z,h_z}(X)\}
\Big]
+\widehat{\E}_{Q}\!\Big[
\varphi(X)\{\widehat\ell_{z,h_z}(X)-1\}
\Big],
\label{eq:aug_gamma}
\end{align}
The empirical divergence constraint \(\widehat D_z(h_z)\) is obtained from
\(D_z(h_z)\) in Equation~\eqref{eq:divergence_map} by replacing
\(\E_{P^z}\) with \(\widehat{\E}_z\).
For each candidate weight \(h_z\), the population counterparts
of these augmented maps are Neyman orthogonal at the true
nuisance functions.
Their first-order derivatives with respect to nuisance
perturbations vanish, leaving products of density-ratio and
regression estimation errors.
This orthogonality applies to the fully indexed maps, in which
the nuisance regressions are evaluated at each candidate weight
\(h_z\).

{We estimate \(\bbeta^*\), defined in
\eqref{eq:beta_pop}, with an empirical analogue of the population
problem. For finitely many sources, \(\widehat{\mathcal M}(\Gamma)\) imposes
\(\widehat A_z(\mu,h_z)=0\), \(\widehat B_z(h_z)=0\), and
\(\widehat D_z(h_z)\leq\Gamma\).
For continuously indexed sources, it imposes
\(\|\widehat A_z(\mu,h_z)\|_2\leq\tau_n\),
\(\|\widehat B_z(h_z)\|_2\leq\tau_n\), and
\(\widehat D_z(h_z)\leq\Gamma+\tau_n\), with \(\tau_n\to0\).}
In both cases, the constraints apply for all
\(z\in\widehat{\mathcal Z}_n\), with \(h_z\in\mathcal H_n(z)\). Following the quadratic formulation in \eqref{eq:beta_pop},
we define
\be\label{eq:linear_est}
\widehat\mu
:=
\arg \min_{\mu\in\widehat{\mathcal M}(\Gamma)}
\frac{1}{2}\mu^\top\widehat\Sigma_Q^{-1}\mu,
\qquad
\widehat{\bbeta}
:=
\widehat\Sigma_Q^{-1}\widehat\mu ,\qquad \widehat\Sigma_Q:=\widehat{\E}_Q(XX^\top).
\ee

For implementation, we adopt three-fold cross-fitting following
\cite{chernozhukov2018double}, assigning separate folds to density-ratio estimation,
regression fitting, and constraint evaluation.
To avoid repeated regression fitting as the candidate weights
vary, we first obtain \(\widetilde h_z\) from a preliminary
plug-in fit without regression adjustments. We estimate
\(m_{z,\widetilde h_z}\) and \(\ell_{z,\widetilde h_z}\)
once per rotation, hold them fixed in \eqref{eq:linear_est},
and average the three coefficient estimates.
Bias reduction depends on how closely the fixed adjustments
approximate the conditional means under the final weights.
Assumption~S.4 controls this discrepancy.
The numerical implementation approximates the empirical
constraints with penalties. Supplementary
Sections~S.2.2, S.2.3,
and~S.5.3 provide algorithmic
and optimization details.

Because \(U_z\) and target outcomes are unobserved, the divergence 
budget \(\Gamma\) cannot be estimated directly. Treating the sources and target as draws from a common
hyperpopulation, we construct an observable reference scale from
divergences among the source distributions of \(Y\mid X\). Specifically, let
\(\widehat P^z_{Y\mid X}\) denote the estimated conditional outcome
distribution at source \(z\), and define
\be\label{eq:Gamma_dd}
\widehat\Gamma_{\mathrm{dd}}
:=
\max_{z\neq z'}
\widehat{\E}_z
\left[
D_{f}
\left\{
\widehat P^z_{Y\mid X}(\cdot\mid X)
\,\big\|\,
\widehat P^{z'}_{Y\mid X}(\cdot\mid X)
\right\}
\right].
\ee
This maximum provides a source-based reference scale
for the sensitivity analysis and the
NHANES application. Implementation details appear in
Supplementary Section~S.5.3.1.

\section{Theoretical guarantees}
\label{sec:thm}

Our theoretical analysis consists of two parts. We first establish convergence of the worst-case risk for linear
prediction with finite and continuously indexed sources
and for KRR.
For finite-source linear prediction, we also derive a
faster coefficient convergence rate under additional
regularity conditions.
Throughout this section, the divergence budget $\Gamma>0$
is fixed and deterministic.

\subsection{Worst-case risk convergence}
\label{sec:thm_risk}
For finite-source linear prediction, we evaluate any predictor
$\bbeta\in\mathbb R^p$ by its robust excess risk
\[
\mathcal E(\bbeta)
=\inf_{\mu\in\mathcal M(\Gamma)}R(\bbeta^*;\mu)
-\inf_{\mu\in\mathcal M(\Gamma)}R(\bbeta;\mu),
\]
which measures the worst-case reward shortfall of $\bbeta$
relative to $\bbeta^*$.
Our convergence analysis relies on the regularity conditions in
Supplementary Section~S.3.1.
These conditions combine tools from sieve estimation, double machine
learning \citep{chernozhukov2018double}, and perturbation analysis
\citep{bonnans1998optimization}.
Specifically, Assumption~S.1 imposes standard moment,
overlap, sample-size, and covariance conditions, while
Assumption~S.2 requires the weights of each feasible
population moment to be uniformly approximable in $\mathcal H_n(z)$.
Uniform empirical errors of the constraint maps and the cross-fitted
debiasing remainder are controlled by
Assumptions~S.3 and~S.4. Assumption~S.5 ensures nonemptiness,
convexity, and local stability of the moment sets.

\begin{Th}
\label{thm:risk_multi}
Consider the target in \eqref{eq:beta_pop} and the estimator in
\eqref{eq:linear_est} with $\mathcal Z=\{1,\ldots,K\}$ and fixed $K$.
Suppose Supplementary
Assumptions~S.1--S.5
hold.
Then, for all sufficiently large $n$, with probability at least
$1-C(\alpha_n+\gamma_n)$,
\[
0\le\mathcal E(\widehat\bbeta)
\lesssim\eta_n:=\delta_n+\varepsilon_n+r_n^{\mathrm{db}}.
\]
Here $\delta_n$ is the uniform $L^2(P^z)$ sieve approximation error for
the weights, $\varepsilon_n$ bounds the uniform estimation errors of the
constraint maps and target covariance, and $r_n^{\mathrm{db}}$ bounds
the debiasing remainder.
The latter two bounds fail with probability at most $\alpha_n$ and
$\gamma_n$, respectively.
\end{Th}

Theorem~\ref{thm:risk_multi} guarantees that the worst-case reward of
$\widehat\bbeta$ converges to the population optimum at rate $\eta_n$.
This rate decomposes directly into sieve approximation, empirical
estimation, and debiasing errors.

The same analysis extends to continuously indexed sources and KRR.
In the continuous-source setting, $\varepsilon_n$ also absorbs localized
sampling fluctuations and smoothing bias.
Discretizing the source continuum onto a finite grid incurs an
additional error $\omega(b_n)$.
To maintain feasibility under a shared sieve, we relax the empirical
constraints by $\tau_n=C_{\mathrm{cont}}\eta_n$ for a sufficiently large
constant $C_{\mathrm{cont}}$.
In the KRR setting of Supplementary Section~S.2.4, we
evaluate performance by the excess regularized risk
$\mathcal E_\lambda(w)$ relative to $w_\lambda^*$ for fixed $\lambda>0$. We define $w_\lambda^*$ and its estimator $\widehat w_\lambda$ in Supplementary Section~S.2.4.
By Supplementary Assumption~S.7 and
Lemma~S.7, projecting onto the target subspace and
estimating the covariance operator contribute additional errors $\rho_N$
and $\sqrt{\log N/N}$.

\begin{Cor}
\label{cor:risk_extensions}
Suppose Supplementary
Assumptions~S.1--S.4 hold in
their respective settings.
For all sufficiently large $n$, the following bounds hold.
\begin{enumerate}
\item Under Supplementary
Assumption~S.6, the localisation and grid-coverage
conditions hold with probability at least $1-\rho_n$.
Consequently, the estimator for continuously indexed sources in Supplementary
Algorithm~S.2 satisfies
\[
0\le\mathcal E(\widehat\bbeta)
\lesssim\eta_n+\omega(b_n)
\]
with probability at least $1-C(\alpha_n+\gamma_n+\rho_n)$.
\item Consider finitely many sources and
fixed $\lambda>0$.
Under Supplementary Assumption~S.7, with probability
at least $1-C(\alpha_n+\gamma_n+N^{-1})$,
\[
0\le\mathcal E_\lambda(\widehat w_\lambda)
\le C_\lambda\left\{\eta_n+\rho_N+
\sqrt{\frac{\log N}{N}}\right\},
\]
where $C_\lambda$ depends only on fixed population quantities, the
kernel bound, and $\lambda^{-1}$.
\end{enumerate}
\end{Cor}

When $\Sigma_Q\succ0$, the worst-case reward is strongly concave in
$\bbeta$.
In particular,
\[
\mathcal E(\bbeta)
\ge\frac12(\bbeta-\bbeta^*)^\top\Sigma_Q(\bbeta-\bbeta^*)
\gtrsim\|\bbeta-\bbeta^*\|_2^2.
\]
Combined with Theorem~\ref{thm:risk_multi}, this bound yields
$\|\widehat\bbeta-\bbeta^*\|_2\lesssim\eta_n^{1/2}$ with probability at
least $1-C(\alpha_n+\gamma_n)$.
Supplementary Corollary~S.1 establishes analogous
parameter rates for continuously indexed sources and KRR, where the
ridge penalty induces strong convexity of the regularized risk.
Explicit rates for specific sieve classes appear in Supplementary
Section~S.3.

\subsection{Sharp coefficient convergence rates}
\label{sec:thm_fast}
We now sharpen the coefficient error bound for finite-source linear
prediction from $\eta_n^{1/2}$ to $\eta_n$ by profiling out the
source weights $h_z$. For a given predictive moment $\mu$, define the profile
for source $z$ by
\begin{equation}
d_z(\mu)=\inf\{D_z(h): h\ge0\text{ measurable},\
A_z(\mu,h)=0,\ B_z(h)=0\}.
\label{eq:profile_main}
\end{equation}
Where the profile infima are attained, $\mu$ belongs to
$\mathcal M(\Gamma)$ if and only if $d_z(\mu)\le\Gamma$ for
every source $z$. These inequalities express the aligned constraints in terms of $\mu$ alone.
We further define $\mathcal U=\overline B(\mu^*,r_0)$ as the closed Euclidean
ball of fixed radius $r_0>0$ around the population minimizer $\mu^*$ in \eqref{eq:beta_pop}.

\begin{assumption}[Local regularity for the sharp coefficient rate]
\label{ass:fast_rate_multi}
Suppose $\Phi=((XY)^\top,\varphi(X)^\top)^\top$ is bounded,
$1\in\mathcal S_n(z)$ for every $z$,
and let $a<1<b$ be the bounds on the sieve weights.
The following conditions hold uniformly over $z$ and
$\mu\in\mathcal U$ for all sufficiently large $n$.
All probabilistic bounds hold jointly across the three
rotations with probability at least $1-C(\alpha_n+\gamma_n)$.

\begin{enumerate}
\item
The convex generator $f$ has a Lipschitz continuous second
derivative on $[a,b]$, with $\inf_{v\in[a,b]}f''(v)>0$.

\item
There exists a common moment $\mu^\circ\in\mathbb R^p$
such that $\max_z d_z(\mu^\circ)<\Gamma$.

\item
The minimizer $h^*_{z,\mu}$ in \eqref{eq:profile_main}
is unique up to $P^z$-null sets and satisfies
$a+c\le h^*_{z,\mu}\le b-c$ $P^z$-almost surely
for some constant $c>0$.
It can be approximated by elements of $\mathcal S_n(z)$
with error $O(\delta_n)$ in both population and empirical
$L^2$ norms and $o(1)$ in supremum norm.

\item
The sieve spaces satisfy the regularity conditions in
Supplementary Section~S.4.1.
There exists a deterministic sequence $\zeta_n\ge1$ such that
$\|h\|_\infty\le\zeta_n\|h\|_{L^2(P^z)}$
for all $h\in\mathcal S_n(z)$.

\item
The empirical $L^2$ errors of the density-ratio estimators
are bounded by a deterministic sequence $\bar\varrho_n$
satisfying
\[
\bar\varrho_n^2\lesssim\eta_n,\qquad
\zeta_n(\eta_n+\bar\varrho_n)\to0.
\]
\end{enumerate}
\end{assumption}
Condition~1 of Assumption \ref{ass:fast_rate_multi} holds for KL and quadratic divergences on compact
subintervals of $(0,\infty)$.
The Slater condition in Condition~2 requires a common moment
attainable by every source at a divergence below $\Gamma$
\citep{bonnans1998optimization}. With one source and $\Gamma>0$,
$h\equiv1$ yields such a moment.
Condition~3 leaves room to perturb the profile minimizers
within the weight bounds and controls their sieve approximation error.
Conditions~4 and~5 link sieve growth to density-ratio accuracy
through $\zeta_n$ and require squared empirical $L^2$ error of
order $\eta_n$ or smaller.
Supplementary Section~S.4.1 gives a two-source
KL example with binding budgets and a quadratic-divergence example
with growing B-spline sieves.

\begin{Th}
\label{thm:fast_multi}
For finite-source linear prediction, suppose the conditions of
Theorem~\ref{thm:risk_multi} and Assumption~\ref{ass:fast_rate_multi}
hold, with fixed $K,p,d_\varphi$ and $\Gamma>0$.
For all sufficiently large $n$, with probability at least
$1-C(\alpha_n+\gamma_n)$,
\[
\|\widehat\bbeta-\bbeta^*\|_2
\lesssim\eta_n = \delta_n+\varepsilon_n+r_n^{\mathrm{db}}.
\]
\end{Th}
Theorem~\ref{thm:fast_multi} establishes a linear dependence
of the coefficient error on the underlying approximation and
estimation errors, as in smooth strongly convex optimization.
In the multi-source setting, intersecting smooth moment sets can create
a nonsmooth boundary at the optimum.
Using the smoothness and curvature of the divergence, we control the
source-specific profiles and their gradients uniformly.
A local stability argument \citep{wright2003constraint} then yields the
sharper rate without requiring linear independence of active constraint
gradients or strict complementarity.

We further specialize Theorem~\ref{thm:fast_multi} to
tensor-product B-spline sieves.
Let $s>(p+1)/2$ denote the smoothness
of the population weights on a compact rectangle.

\begin{Cor}
\label{cor:fast_spline_multi}
Suppose the conditions of Theorem~\ref{thm:fast_multi} and
Supplementary Assumptions~S.8
and~S.9 hold.
Choose $q_n\asymp(n/\log n)^{(p+1)/(2s+p+1)}$, assume
$r_n^{\mathrm{db}}\lesssim(\log n/n)^{s/(2s+p+1)}$,
and take $\alpha_n=n^{-A}$ for fixed $A>0$.
For all sufficiently large $n$, with probability at least
$1-C(\alpha_n+\gamma_n)$,
\[
\|\widehat\bbeta-\bbeta^*\|_2
\lesssim\left(\frac{\log n}{n}\right)^{s/(2s+p+1)}.
\]
\end{Cor}
\section{Simulation}\label{sec:sim}

{We examine how alignment affects the width of the
predictive moment set and prediction error under
admissible target shifts. We study three versions of our method: AG-DRoL (multi) for linear prediction with finitely many sources, AG-DRoL (cont) for linear prediction with a continuous source index, and AG-DRoL (KRR) for nonlinear RKHS prediction. In every setting, source and target populations differ through both observed and latent
covariate shifts, and target outcomes are unavailable during training.} Complete data-generating
specifications for all three settings are provided in Supplementary
Section~S.5.1.

{The comparison methods represent several alternative strategies for handling distribution shifts across multiple sources.} {Data-pooling DRO treats the pooled source distribution as a single reference
source and optimizes against an \(f\)-divergence ball centreed at this
distribution. Meta DRO constructs the same ambiguity set separately
for each source and averages the resulting predictors. Group DRoL robustly
aggregates source-specific predictors \citep{wang2025distributionally}.
Importance-weighted least squares (IWLS) adjusts for observable covariate
shift by estimated density ratios \citep{shimodaira2000improving}, whereas
pooled ordinary least squares (OLS) fits a single model to all labelled source observations with equal weight per observation.
The linear and KRR baseline objectives are given in
Section~S.5.2 of the Supplementary Material, and
implementation details are given in Supplementary
Section~S.5.3.}

\subsection{Finite-source linear prediction}
\label{sec:sim_set1}
In the finite-source linear setting, we consider \(K=4\) source
groups with \(p=4\) observed covariates.
The source and target covariates follow
\(X_z\sim\mathcal N(0,s_z^2I_4)\) and
\(X_0\sim\mathcal N(0,I_4)\), respectively, where
\(s=(1.3,1,1,1)\).
Conditional on \(X=x\), the latent variable follows
\(U\mid X=x\sim\mathcal N(\gamma_z^\top x,1)\),
where \(z=0\) denotes the target population.
The outcome is generated as
\(Y=X^\top\bbeta_0+\alpha U\), with
\(\bbeta_0=(1.1,-0.9,0.6,0.7)^\top\) and \(\alpha=1.9\).
The source coefficients \(\{\gamma_z\}_{z=1}^4\) are fixed
across divergence budgets and Monte Carlo replications, and
their values are given in Supplementary
Section~S.5.1.

We consider evaluation budgets \(\Gamma\in\{2,4,6,8\}\), with
500 Monte Carlo replications per budget.
In each replication, we independently draw \(n=1500\) labelled
observations per source and \(N=500\) unlabelled target covariates,
holding the source parameters fixed throughout.
Methods requiring a divergence budget are fitted using \(\Gamma\).

To evaluate prediction performance, we draw \(L={100}\) target
coefficients \(\gamma_0\) from
\(\mathcal N(0.5\mathbf 1_4,2I_4)\),
subject to
\[
\max_{1\le z\le4}
\mathbb E_{X\sim P_X^z}
D_{\mathrm{KL}}\{Q_{\gamma_0}(U\mid X)\,\|\,P^z(U\mid X)\}
\le\Gamma.
\]
These coefficients are drawn independently across budgets and
replications and define target regression functions
\(m_{\gamma_0}(x)=x^\top(\bbeta_0+\alpha\gamma_0)\).
Let \(Q_{\gamma_0}\) denote the corresponding target distribution,
with covariate marginal \(Q_X\).
We measure the relative prediction error of a predictor
\(\widehat m_{\mathrm{method}}\) under \(Q_{\gamma_0}\) by
\be\label{eq:re_error}
\operatorname{Err}_{\mathrm{method}}(\gamma_0)
=
\frac{
\left\{
\E_{Q_X}\!\left[
\{m_{\gamma_0}(X)-\widehat m_{\mathrm{method}}(X)\}^2
\right]
\right\}^{1/2}
}{
\left\{
\E_{Q_X}\!\left[m_{\gamma_0}(X)^2\right]
\right\}^{1/2}
}.
\ee
Within each replication, we summarise the errors across the \(L\)
target distributions by their mean, empirical \(0.95\) quantile,
and sampled maximum. These summaries capture typical performance and performance
under more adverse sampled shifts. Figure~\ref{fig:set1} compares these summaries across methods.

At the smallest divergence budget, $\Gamma=2$, AG-DRoL achieves a mean error comparable to those of pooled OLS and IWLS, while reducing the sampled maximum by $6.0\%$ relative to both baselines. As the divergence budget increases, the upper-tail errors of pooled OLS and IWLS grow more rapidly than those of the DRO baselines. Across all four budgets, AG-DRoL attains the lowest $0.95$-quantile error and sampled maximum. Relative to the best baseline for each budget and error summary, the reductions range from $4.1\%$ to $15.4\%$ for the $0.95$-quantile error and from $6.0\%$ to $16.4\%$ for the sampled maximum.  Supplementary Table~S.3 reports the complete upper-tail summaries along with their Monte Carlo standard errors.
\begin{figure}[htb!]
    \centering
    \includegraphics[width=0.9\linewidth]{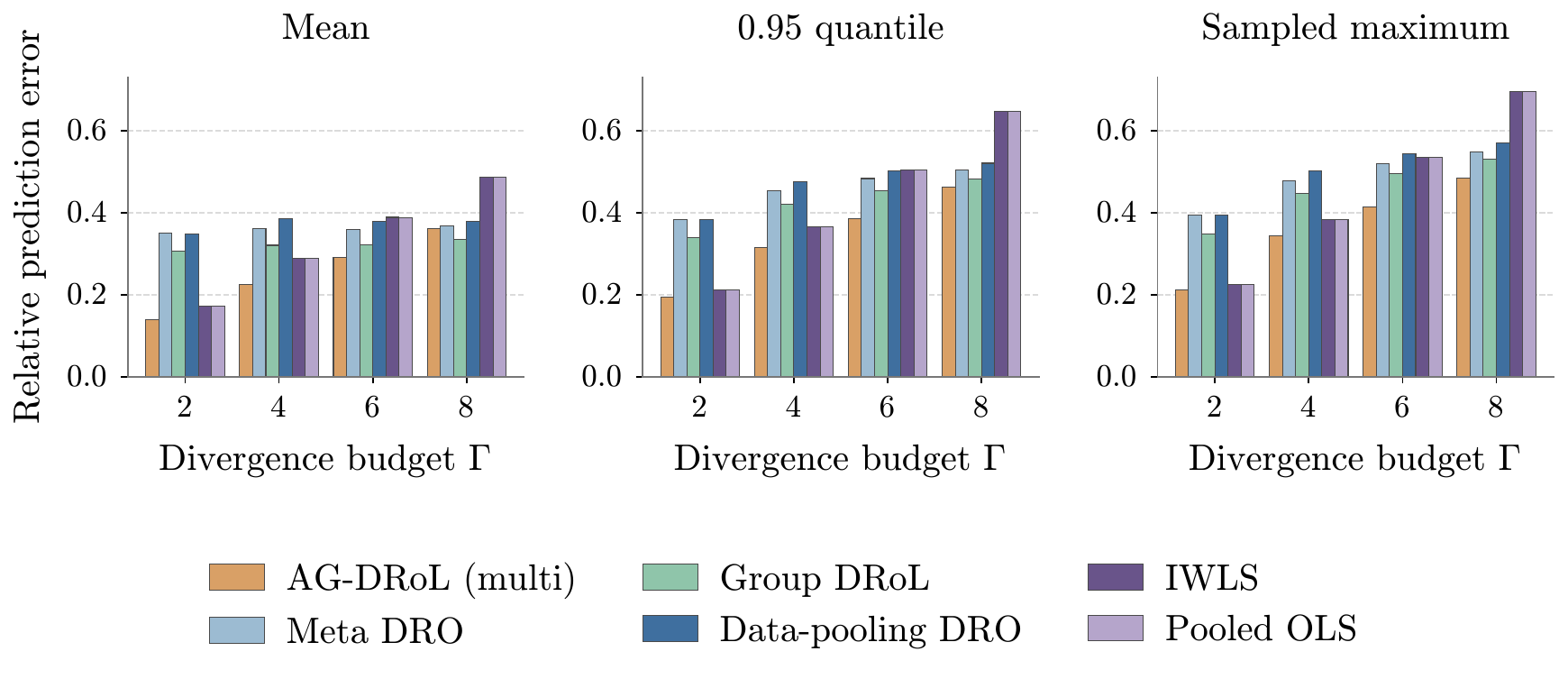}
    \captionsetup{font=footnotesize}
    \caption{Relative prediction errors for linear prediction with finitely indexed sources.\label{fig:set1}}
\end{figure}

To assess sensitivity to the fitting budget, we run 200 Monte
Carlo replications for each evaluation budget
$\Gamma\in\{2,4,6,8\}$. In each replication, we compute the
source-based reference budget $\widehat\Gamma_{\mathrm{dd}}$
as in \eqref{eq:Gamma_dd} and fit predictors at
$0.5\widehat\Gamma_{\mathrm{dd}}$, $\widehat\Gamma_{\mathrm{dd}}$,
and $2\widehat\Gamma_{\mathrm{dd}}$. The three predictors share
the same training data and sampled targets. As shown in
Figure~\ref{fig:sens2}, the three fitting budgets yield similar
upper-tail errors at the two smaller evaluation budgets. At the
two larger budgets, the reference budget yields the lowest mean,
$0.95$-quantile, and sampled-maximum errors.
\begin{figure}[!ht]
    \centering
    \includegraphics[width=0.9\linewidth]{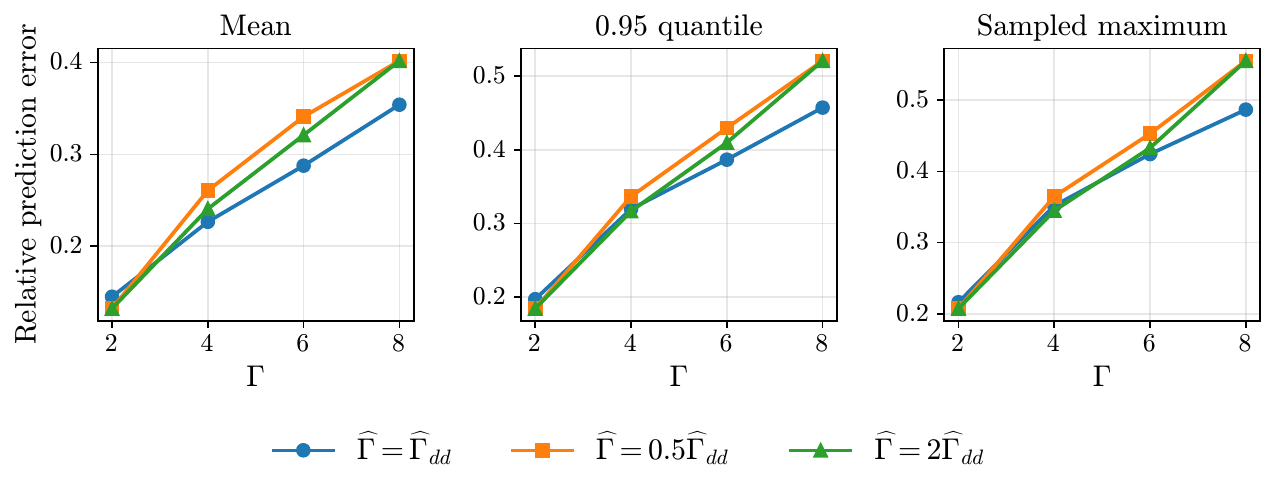}
    \captionsetup{font=footnotesize}
   \caption{Sensitivity of AG-DRoL (multi) to the fitting divergence budget.}
    \label{fig:sens2}
\end{figure}

We also examine moment-set geometry along the common fixed direction
\(a=\bbeta_0/\|\bbeta_0\|_2\).
Alignment reduces the exact population width by
\(38.1\%\)--\(77.3\%\) relative to the minimum single-source width.
The finite-balancing calculations yield the same reductions
to the reported precision.
When we replace population expectations by empirical averages
and restrict the weights to the spline class employed in our
implementation, alignment reduces the numerically computed widths
by \(46.2\%\)--\(65.0\%\) on average over 100 Monte Carlo replications.
Details are provided in Supplementary
Section~S.5.4.

Supplementary Section~S.5.4 presents {a component comparison}
that removes either the nonconstant covariate-balancing constraints
or the debiasing correction. Removing either component generally increases the sampled-maximum
error, with a larger increase when the balancing constraints
are removed. Supplementary
Table~S.1 also shows that norm-matched pooled OLS
attains a sampled maximum similar to that of AG-DRoL, suggesting
that prediction shrinkage accounts for much of the improvement
over unscaled pooled OLS. We also compare AG-DRoL with anchor regression without observed
covariate shift in Supplementary Section~S.5.4. AG-DRoL has comparable mean error at \(\Gamma=2\).
At larger budgets, it reduces mean error by approximately
\(24\%\)--\(29\%\) and lowers both upper-tail errors. Alignment
also substantially reduces population moment-set widths.

\subsection{Continuously indexed sources and nonlinear prediction}
\label{sec:sim_extensions}

We further examine AG-DRoL under continuously indexed sources and
nonlinear prediction. Both experiments are evaluated by the relative prediction
error defined in \eqref{eq:re_error}.
Supplementary Section~S.5.1 gives the
data-generating specifications.

For the continuous-index setting, we compare AG-DRoL (cont) with Data-pooling DRO, pooled OLS, and IWLS over
\(\Gamma=2,4,6,8\). Meta DRO and Group DRoL are omitted because they
require finitely indexed sources. For nonlinear prediction, we compare
AG-DRoL (KRR) with Pooled KRR, Group DRoL (KRR), Data-pooling DRO (KRR), and
Meta DRO (KRR), with a common radial basis function kernel.

\begin{figure}[htb!]
    \centering
    \includegraphics[width=0.9\linewidth]{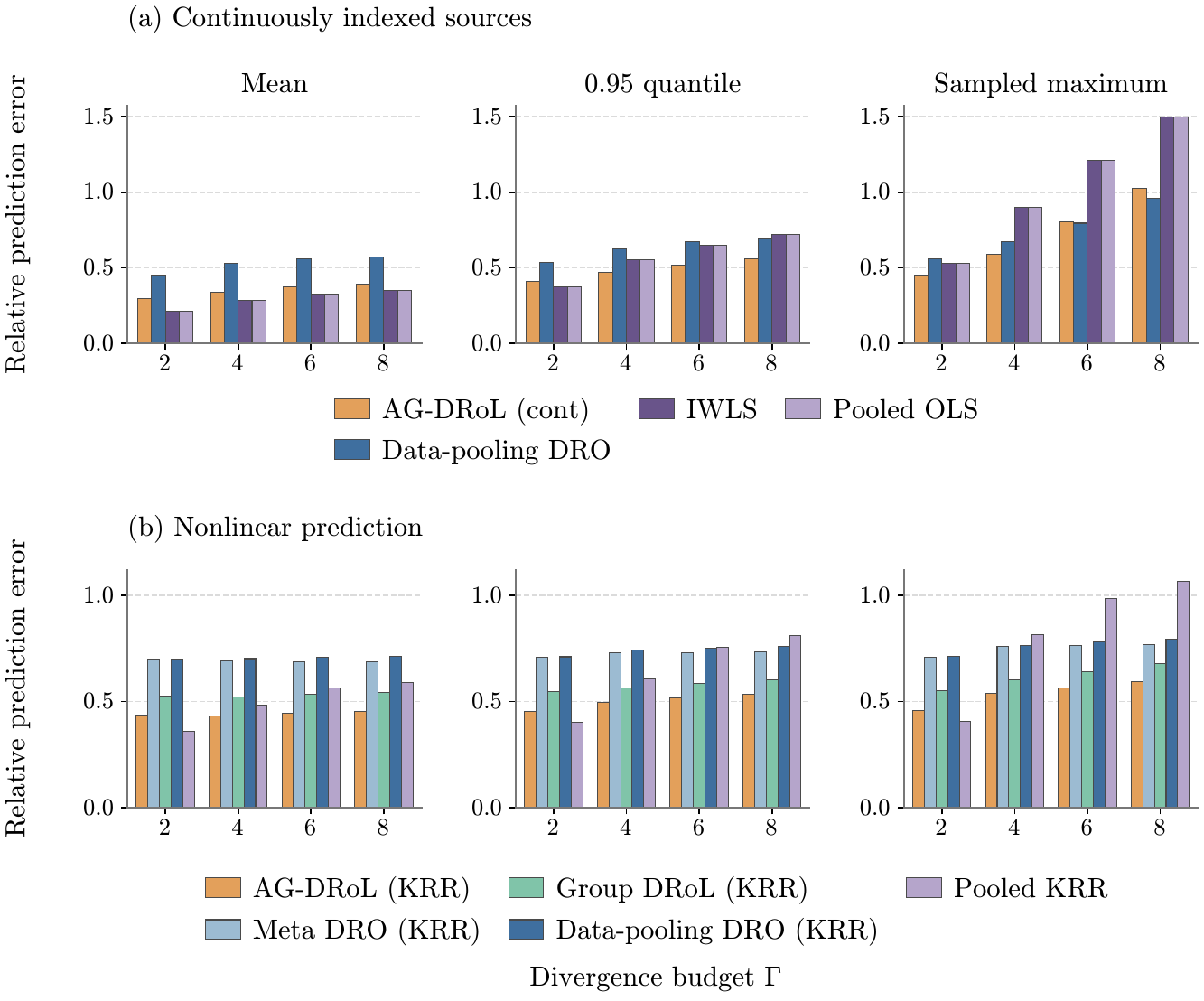}
    \captionsetup{font=footnotesize}
    \caption{Relative prediction errors for continuously indexed sources and nonlinear KRR prediction.}
    \label{fig:cont_krr}
\end{figure}
In the continuous-index setting (Figure~\ref{fig:cont_krr}(a)), AG-DRoL balances average accuracy and worst-case protection under severe shifts. It achieves a lower sampled maximum than pooled OLS and IWLS across all budgets, reducing the worst-case error over pooled OLS by $31.5\%$--$34.3\%$ at larger budgets. As $\Gamma$ grows, its mean error also approaches those of the non-robust estimators. Against Data-pooling DRO, AG-DRoL yields smaller mean and $0.95$-quantile errors at every budget. Specifically, at $\Gamma=8$, the mean error drops from approximately $0.57$ to $0.39$. Its sampled maximum stays lower or similar through $\Gamma=6$ and increases only slightly at $\Gamma=8$.

In the nonlinear KRR setting (Figure~\ref{fig:cont_krr}(b)), Pooled KRR has the lowest upper-tail
errors at \(\Gamma=2\), where tighter limits on latent shifts
may reduce the benefits of robust fitting.
For \(\Gamma\in\{4,6,8\}\), AG-DRoL (KRR) has the lowest mean
error, \(0.95\)-quantile error, and sampled maximum. Its mean
error is \(10.9\%\)--\(16.6\%\) below the lowest baseline value.
The corresponding reductions are \(11.6\%\)--\(11.9\%\) for
the \(0.95\)-quantile error and \(10.8\%\)--\(12.2\%\) for the
sampled maximum.

\FloatBarrier
\section{Robust prediction across NHANES survey cycles}
\label{sec:real}

We examine prediction across NHANES survey cycles
\citep{nhanes}. We analyse 14 outcomes covering adiposity,
blood pressure, glycaemic control, lipid metabolism, haematological status,
and liver and kidney function. These outcomes capture
complementary dimensions of cardiometabolic health and physiological
function across multiple organ systems
\citep{lloyd2022life,liu2018new}. The predictors include demographic, socioeconomic, and behavioural
characteristics, as well as dietary intake.

We analyse adults aged 20--79 years in unweighted,
outcome-specific complete-case samples.
Four cycles spanning 1999--2006 provide labelled source data,
and each of five cycles spanning 2009--2018 serves as a
separate target with outcomes withheld during fitting.
We omit the 2007--2008 cycle to leave a temporal gap.
Changes in observed population characteristics and unmeasured
outcome-relevant covariates may both limit transportability
\citep{jenkins2021continual,ji2023large}.
Supplementary Tables~S.4
and~S.5 detail the study design,
predictors, and outcomes.

We compare AG-DRoL with Meta DRO, Group DRoL, Data-pooling DRO,
and pooled regression under both linear and KRR implementations,
and additionally include IWLS
in the linear setting.
All methods are described in Section~\ref{sec:sim}. For all methods involving a divergence budget, we set
$\Gamma=2\widehat\Gamma_{\mathrm{dd}}$, with
$\widehat\Gamma_{\mathrm{dd}}$ defined in \eqref{eq:Gamma_dd}. We evaluate prediction in the later survey cycles by \(R^2\) and
source-standardized mean squared error (MSE). All outcomes, predictions, and source standard deviations below
are expressed on the analysis scales specified in Supplementary
Table~S.5. For target cycle \(t\), let \(\mathcal I_t\) be the set of indices
of the observations included in the evaluation.
The evaluation sample size is \(n_t=|\mathcal I_t|\), and its mean
outcome is \(\overline Y_t=n_t^{-1}\sum_{i\in\mathcal I_t}Y_i\). For method \(m\), with prediction \(\widehat Y_{i,m}\), the
cycle-specific \(R^2\) is
\(R_{t,m}^2=1-\sum_{i\in\mathcal I_t}(Y_i-\widehat Y_{i,m})^2/
\sum_{i\in\mathcal I_t}(Y_i-\overline Y_t)^2\).
We also compute
\(\operatorname{MSE}_{t,m}^{\mathrm{std}}
=n_t^{-1}\sum_{i\in\mathcal I_t}(Y_i-\widehat Y_{i,m})^2/
s_{\mathrm{src}}^2\), where \(s_{\mathrm{src}}\) is the outcome standard
deviation in the pooled labelled sources. 
We report the equally weighted mean across target cycles
and the worst-cycle performance, defined by the minimum
$R^2$ or maximum source-standardized MSE.
{We also quantify uncertainty in the target evaluation using 2000 bootstrap resamples,
sampling participants with replacement within each target
cycle and preserving its original sample size.
Fitted predictors are held fixed, and all methods share
the same resampled participants.}

\begin{figure}[!ht]
    \centering
    \includegraphics[width=0.9\linewidth]{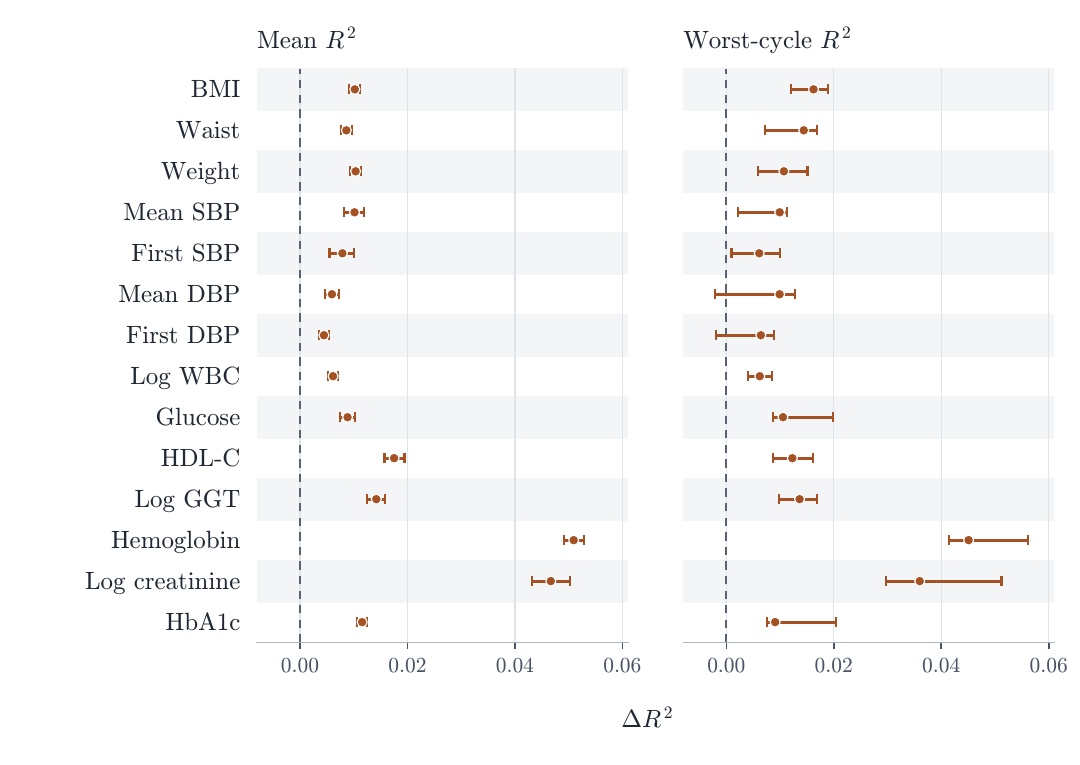}
    \captionsetup{font=footnotesize}
    \caption{Paired $R^2$ gains of AG-DRoL (KRR) over Pooled KRR with 95\% bootstrap confidence intervals.}
\label{fig:nhanes_krr_r2_gains}
\end{figure}

{
Among the KRR-based methods, AG-DRoL achieves the highest
mean $R^2$ for all 14 outcomes and the highest worst-cycle
$R^2$ for 12, ranking among the top two for 13.
To quantify the gains over conventional data pooling,
Figure~\ref{fig:nhanes_krr_r2_gains} compares AG-DRoL with
Pooled KRR and reports paired bootstrap confidence intervals (CIs).
Haemoglobin and log creatinine show the largest gains in
Figure~\ref{fig:nhanes_krr_r2_gains}.
For both outcomes, AG-DRoL improves mean and worst-cycle
$R^2$ by 30\%--34\% relative to the best competing KRR method
for each metric.
For haemoglobin, the absolute gains over Pooled KRR are
\(0.051\) (95\% CI \([0.049,0.053]\)) in mean $R^2$ and
\(0.045\) (\([0.041,0.056]\)) in worst-cycle $R^2$.
For log creatinine, the gains are
\(0.047\) (\([0.043,0.050]\)) in mean $R^2$ over Pooled KRR
and \(0.036\) (\([0.029,0.053]\)) in worst-cycle $R^2$
over Group DRoL (KRR).}
The source-standardized MSE results provide complementary
evidence. AG-DRoL ranks among the top two KRR-based methods
for all 14 outcomes in both mean and worst-cycle MSE.

For the linear implementation, AG-DRoL provides balanced
performance across outcomes, ranking among the top two
methods in mean \(R^2\) for 9 of the 14 outcomes and in
worst-cycle \(R^2\) for eight.
Complete \(R^2\) and source-standardized MSE results, with
bootstrap standard errors, are provided for both the KRR and
linear implementations in Supplementary
Section~S.6.

\section{Discussion}\label{sec:dis}
AG-DRoL combines complementary source restrictions by intersecting
predictive moment sets.
Under joint compatibility, alignment preserves the true target moment
and can tighten the worst-case reward bound.
In simulations, this intersection substantially reduces moment
uncertainty and yields generally lower upper-tail prediction errors.
In the NHANES application, AG-DRoL improves mean and worst-cycle $R^2$,
with the largest gains under KRR.
Our theory establishes worst-case risk convergence rates across all
three settings.
For finite-source linear prediction, we further sharpen the coefficient
rate to match the underlying approximation and estimation errors.

Several directions merit future investigation. First, the proposed
framework could be extended to incorporate auxiliary information about the
target population. External population summaries could help calibrate
$\Gamma$, while a small labelled target sample could help select both
the divergence budget and the predictor. It would also be useful to
study how heterogeneity across sources can guide budget calibration for
new target populations.
Second, the idea of predictive moment alignment could be extended to
representation learning. For neural network predictors, aligning
predictive moments in a learned feature space could help learn
features that predict reliably across different populations. An
interesting theoretical question is how the complexity of these
learned features affects the convergence rate in
Theorem~\ref{thm:fast_multi}.

\subsection*{Supplementary material}
The supplementary material contains proofs of the theoretical
results, implementation details, additional simulation studies,
and further results from the NHANES analysis.

\subsection*{Data and code availability}
The NHANES data used in the empirical analysis are publicly
available from the National Center for Health Statistics;
see \citet{nhanes}. The implementation of AG-DRoL is available
at \url{https://github.com/tianyingw/AG-DRoL}.
\subsection*{Acknowledgements}
During the preparation of this manuscript, the authors used ChatGPT for language polishing and as an auxiliary check of parts of the mathematical derivations and proofs. The authors reviewed and independently verified all AI-assisted output and take full responsibility for the content.
\subsection*{Disclosure statement}
The authors declare no competing interests.
\begingroup
\singlespacing
\newcommand{\reftextsize}{10pt}
\newcommand{\refbaselineskip}{14pt}
\renewcommand{\bibfont}{\fontsize{\reftextsize}{\refbaselineskip}\selectfont}
\setlength{\bibsep}{0pt}
\bibliographystyle{abbrvnat}
\bibliography{DRO_TW_v1}
\endgroup

\end{document}